\documentclass[prl,superscriptaddress, twocolumn, footinbib]{revtex4}
\usepackage{graphicx}
\usepackage{color}
\usepackage{amssymb,amsfonts,amsmath}
\usepackage{natbib}
\usepackage{epstopdf}
\usepackage{subfigure}
\usepackage{color}
\usepackage{soul}

\begin{document}

\title{Theory of Finite Vicsek Flocks: Underdamped Shape Oscillations and Boundary Fluctuations}

\author{M. Brambati}
\affiliation{Dipartimento di Scienza e Alta Tecnologia and Center for Nonlinear and Complex Systems,
Universit\`a degli Studi dell'Insubria, Como, Italy}
\affiliation{I.N.F.N. Sezione di Milano, Milano, Italy}
\author{G. Baj}
\affiliation{Dipartimento di Scienza e Alta Tecnologia and Center for Nonlinear and Complex Systems,
Universit\`a degli Studi dell'Insubria, Como, Italy}
\author{F. Ginelli}
\affiliation{Dipartimento di Scienza e Alta Tecnologia and Center for Nonlinear and Complex Systems,
Universit\`a degli Studi dell'Insubria, Como, Italy}
\affiliation{I.N.F.N. Sezione di Milano, Milano, Italy}

\begin{abstract}
Like liquid droplets, finite flocks have well-defined boundaries
and fluctuating shapes. We develop an annealed graph theory -- a
microscopic analogue of linearized Toner-Tu hydrodynamics -- of
Vicsek flocks held together by weak attractive torques growing 
with neighbour separation. Despite their overdamped microscopic
dynamics, large flocks display underdamped shape oscillations
as self-propulsion turns attraction into a restoring force.
We relate flock size to oscillation time through individual
speed and mean polarization. The boundary structure factor
decays as $m^{-3}$, more steeply than in equilibrium droplets.
Numerical simulations support both predictions.\end{abstract}
\maketitle

Fascination with {\it flocking}, the collective motion of large animal
groups, helped launch the field of active matter
\cite{ramaswamy2010mechanics} and has fuelled
a fruitful line of research on the physics of collective motion. It
has uncovered a rich nonequilibrium phenomenology
\cite{vicsek1995novel, gregoire2004onset, chate2008collective,
  bertin2009hydrodynamic, solon2015phase,
  kursten2020dry, codina2022small} and sparked a theoretical debate
that has yet to subside\cite{ toner2012reanalysis, mahault2019quantitative, chate_solon, chen2025inconvenient,chate2025comment,
chen2025response,chate2025continuing}. Much of our current understanding of this
collective phenomenon, however, stems from the study of the bulk
behavior of systems approaching the thermodynamic limit\cite{toner1995long, toner1998flocks}.
Yet the very systems that inspired this research are
intrinsically finite. Even a casual observation of a flock
of birds or a school of fish reveals well-defined boundaries
and coherent shape fluctuations, suggesting an intriguing
analogy with equilibrium liquid droplets.

Unlike a droplet, however, the original Vicsek model has no intrinsic cohesion:
alignment alone cannot hold a group together in open space, and additional
attractive interactions are needed \cite{chate2008modeling}.
This remains true when
metric interactions are replaced by topological ones
\cite{ginelli2010relevance}, whose empirical relevance is supported by
observations of starling flocks \cite{Ballerini}.
Attractive interactions are indeed present in earlier zonal models \cite{reynolds1987flocks,
couzin2002collective} and were first introduced in the physics literature, via a pairwise short-range repulsive–attractive force with an
equilibrium distance $r_e$ \cite{gregoire2003moving}.
While such models can produce cohesive and polarized groups for
sufficiently strong attraction, the existence of a preferred separation 
typically induces a liquid-like positional structure, with
short-range order and damped oscillations in the pair correlation
function. By contrast, empirical
observations suggest that collectively moving groups, such as starling flocks, are
largely structureless beyond the exclusion scale set by body size
\cite{ballerini2008empirical, cavagna2008new}.
This structural difference may be addressed by imposing balanced topological interactions (such as
Voronoi neighbours \cite{ginelli2010relevance}) and weak attraction \cite{camperi2012spatially}, so that the typical
neighbour distance greatly exceeds the equilibrium distance
$r_e$, which then becomes largely irrelevant.

In this weak-cohesion regime, the flock is held together without a preferred
spacing between its members. What, then, determines its size? How do its
boundary and global shape fluctuations relate to the collective modes of the
bulk? Can we derive experimentally testable scaling laws for these observables?
And how far does the analogy with equilibrium liquid droplets extend within the theoretical
framework of Vicsek-like models \cite{chate2020dry}
and Toner--Tu hydrodynamics
\cite{toner1998flocks}?

In this Letter, we address these questions with an 
annealed graph theory of finite Vicsek flocks in the weak-cohesion
regime. Like alignment, attraction
is taken to be behavioural, with individuals
steering their self-propulsion direction towards their
neighbours \cite{Katz2011, gautrais2012deciphering} rather than 
exerting direct forces on one another's centers of mass.
Accordingly, we represent attraction by an
overdamped torque acting on the self-propulsion heading.
We take its strength to grow linearly with neighbour
separation, consistent with observations of fish shoals
\cite{gautrais2012deciphering}. We restrict ourselves to two
spatial dimensions. We argue that this description applies to many
natural examples of collective motion in which gravity favours
horizontal motion and suppresses vertical fluctuations
\cite{toner1998flocks,ballerini2008empirical}.

Our main analytical and numerical results are twofold. First, we show
that sufficiently large cohesive flocks display underdamped collective
modes despite the first-order and overdamped nature of the
microscopic Vicsek dynamics, putting forward an experimentally testable
relation between the characteristic shape-oscillation
timescale and the typical flock size, involving only directly
measurable quantities.
Second, we show that boundary fluctuations are more strongly dominated
by long-wavelength deformations than those in two-dimensional
equilibrium droplets~\cite{tuzel2010}. Their scaling
properties are predicted by the same theory of collective modes and are also amenable to direct experimental verification.

For concreteness, we consider a topological Vicsek model
\cite{ginelli2010relevance} with
pairwise alignment
and behavioral attraction. $N$ particles move 
with constant speed $v_0$ in unbounded space and are described by their
position ${\bf r}_i^t$ and unit heading $\hat{\bf s}_i^t=(\cos
\theta_i^t, \sin
\theta_i^t)$, $i=1,2,\ldots
N$. Behavioral alignment provides the usual overdamped torque aligning $\hat{\bf
  s}_i$ with the headings of its topological neighbours, while
behavioral attraction consists of a second torque term aligning $\hat{\bf
  s}_i$ towards the separation vector ${\bf r}_{ij}={\bf
  r}_j - {\bf r}_i$. Short-range repulsion is neglected for simplicity.
We have the discrete-time dynamics
\begin{eqnarray}
  \theta_i^{t+1} &\!=\!& \mbox{Arg}\left[\hat{\bf s}_i^t + \sum_{j} {\cal N}_{ij} \left(\gamma\hat{\bf s}_j^t + \beta {\bf r}_{ij}^t\right) +  m_i \eta\, {\bf z}_i^t \right]
\nonumber\\
{\bf r}_i^{t+1} &=& {\bf r}_i^t + v_0 \,\hat{\bf
  s}_i^{t+1}
\label{eq:VM}
\end{eqnarray}
where $\gamma$, $\beta$ and $\eta$ are, respectively, the alignment,
attraction and noise parameters, $\mbox{Arg}[{\bf
  u}]$ returns the polar angle of vector ${\bf u}$
and the ${\bf z}_i^t$ are independent, uniformly distributed random unit vectors.
The time-dependent connectivity matrix is ${\cal N}_{ij}=1$ if
particles $i$ and $j$ are Voronoi neighbours
at time $t$ and ${\cal
  N}_{ij}=0$ otherwise, with $m_i = \sum_j
{\cal N}_{ij}$ the number of topological neighbours of particle $i$.

\begin{figure}[t!]	
 \includegraphics[width=0.48\textwidth]{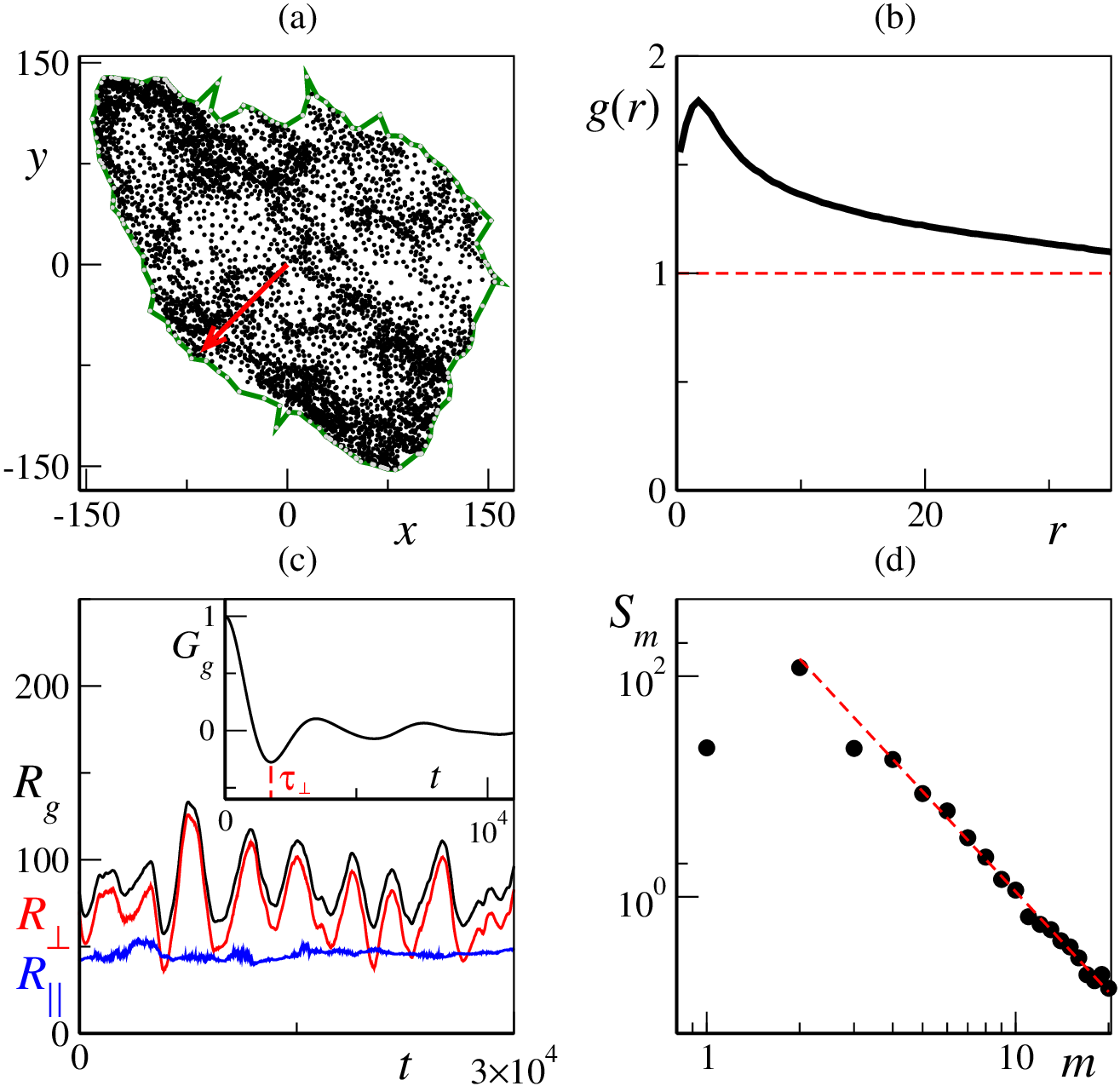}
\vspace{0.1cm}
	\caption{Cohesive flock with $N=5000$, $\beta=0.01$ and $\eta=0.3$.
(a) Stationary state snapshot in the centre-of-mass frame. Green line:
$\alpha$-shape boundary with $\alpha=3 a$. The red arrow marks the mean direction of motion.
(b) Pair correlation function $g(r)$. The dashed red line marks the
uncorrelated limit $g=1$.
(c) Time series of the gyration radius $R_g$ (black) and of its perpendicular,
$R_\perp$ (red), and parallel, $R_\parallel$ (blue), components. 
Inset: connected autocorrelation $G_g(t)$ of $R_g^2$ normalized so
that $G_g(0)=1$. The vertical
dashed line marks the characteristic transverse autocorrelation time $\tau_\perp$.
(d) Connected boundary structure factor $S_m$ (see text). Red dashed line
$\sim m^{-3}$. }
\label{fig:flock}
\end{figure}

In the following we fix $\gamma=1$ and
$v_0=0.5$ unless otherwise stated and study this model in
the strongly aligned regime, where the polar
order parameter \mbox{${\bf P}=\frac{1}{N} \sum_{i=1}^N \hat{\bf s}_i$} has
nearly unit amplitude, $P=\|{\bf P}\| \approx 1$, as observed, e.g.,
in starling flocks 
\cite{cavagna2010scale}. We first illustrate the phenomenology
of the model in a representative case, $N=5000$, $\beta=0.01$ and $\eta=0.3$. After a transient, the flock reaches a statistically
stationary state, remaining cohesive and strongly polarized,
$\Phi=\langle P \rangle\simeq 0.96$ ($\langle \cdot \rangle$ denotes time-averages), with a well defined
boundary $\partial{\cal F}$ that can be identified by an $\alpha$-shape
construction \cite{edelsbrunner2003shape}. A
typical snapshot is shown in Fig.~\ref{fig:flock}a. Note
that in finite flocks the mean direction of motion
$\psi=\mbox{Arg}\left[\hat{\bf p}\right]$, with $\hat{\bf p}={\bf
  P}/P$, slowly diffuses, as
can be appreciated in the corresponding movie shown in the Supplemental Material (SM) \cite{SM}. 

To characterize flock structure and shape we use three observables. Spatial
correlations are measured by the pair correlation function $g(r)$, corrected
for boundary effects as in Ref.~\cite{cavagna2008new}. Flock size and shape are described by the squared gyration radius
$R_g^2=N^{-1}\sum_i\|{\bf r}_i-{\bf r}_{\rm cm}\|^2$ (with ${\bf r}_{\rm cm}$ the
center of mass) which we decompose as $R_g^2=R_\parallel^2+R_\perp^2$ into its
components along and transverse to the mean direction of motion. The
square root of its time average defines the linear flock size
$L=\sqrt{\langle R_g^2\rangle}$.
Finally, boundary deformations away from a circular shape are characterized by the boundary structure
factor $S_m=\langle|\tilde{r}_m|^2\rangle-|\langle\tilde{r}_m\rangle|^2$, where
$\tilde{r}_m$ are
the Fourier coefficients of the boundary polar parametrization
$r(\theta)$ about the center of mass. See End Matter
(EM) for more details. 

The pair correlation function, shown in Fig.~\ref{fig:flock}b, displays a single maximum at distances smaller
than the mean Voronoi neighbours distance $a\simeq 2.5$, followed by a
smooth decay towards $g=1$ without further neighbor shells, as in starling flocks
\cite{ballerini2008empirical, cavagna2008new}.
Flock shape, on the other hand, fluctuates strongly. The gyration radius $R_g$
and its component $R_\perp$ transverse to the mean direction of motion display
large quasi-periodic oscillations, while the longitudinal component
$R_\parallel$ fluctuates only weakly (see
Fig.~\ref{fig:flock}c). The inset of Fig.~\ref{fig:flock}c
highlights the characteristic timescale $\tau_\perp$ of transverse underdamped
oscillations that can be estimated from the first minimum of the
connected autocorrelation function $G_g(t) = \langle R_g^2(t) R_g^2(0) \rangle-\langle R_g^2\rangle^2$. On average
flocks are elongated in the transverse direction, and their boundary
deformations, quantified by the structure factor
$S_m$, are dominated by elongation fluctuations, the $m=2$ mode. Interestingly, as shown in
Fig.~\ref{fig:flock}d, their algebraic
decay is well fitted by $S_m\sim m^{-3}$.

In the following we rationalize these observations within a linear theory of
the collective transverse modes. It is convenient to work in continuous
time \footnote{Eqs.~(\ref{eq:cont}) are formally obtained from Eqs.~(\ref{eq:VM}) by setting
$\gamma=\gamma'\Delta t$, $\beta=\beta'\Delta t$, $v_0=v_0'\Delta t$ and
$\eta=2\sqrt{\Gamma\Delta t}/\bar{m}$ --- with $\bar{m}\approx 6$ the
mean neighbours number --- and taking the limit $\Delta t\to0$
(primes are dropped in Eqs.~(\ref{eq:cont})).},
\begin{eqnarray}
\dot\theta_i &=& \sum_j{\cal N}_{ij}\,\left[\gamma\sin(\theta_j-\theta_i)
 + \beta\,r_{ij}\,\sin(\phi_{ij}-\theta_i)\right]
 + \xi_i , \nonumber\\
\dot{\bf r}_i &=& v_0 \,\hat{\bf s}_i\,,
\label{eq:cont}
\end{eqnarray}
where $r_{ij}=||{\bf r}_{ij}||$ is the magnitude of the separation vector and $\phi_{ij}$ its polar angle,  and the $\xi_i(t)$ are
Gaussian zero mean scalar white noises with 
$\langle\xi_i(t)\xi_j(t')\rangle=2 \Gamma \delta_{ij}\,\delta(t-t')$.
We are interested in the strong-alignment regime, where polar
order $\Phi$ has
nearly unit amplitude and alignment dominates attraction, $\gamma
\gg a \beta$.

We proceed by a spin wave expansion in the corotating (with $\hat{\bf
  p}$) frame, considering small fluctuations $\delta \theta_i = \theta_i -\psi$, where $\psi$
is the polar angle of $\hat{\bf p}$. We work for simplicity in center of mass coordinates with longitudinal, $y_i=\hat{\bf p}\cdot ( {\bf
  r}_i-{\bf r}_{\rm cm})$, and transverse,
$x_i=\hat{\bf p}^\perp\cdot  ( {\bf
  r}_i-{\bf r}_{\rm cm})$, projections ($\hat{\bf
  p}^\perp=(-\sin \psi, \cos \psi)$). 
Further introducing the symmetric Voronoi graph Laplacian $ {\cal
  L}_{ij}=\delta_{ij} \left(\sum_h
  {\cal N}_{ih}\right) - {\cal N}_{ij}$ we obtain to leading order in the spin-wave expansion 
\begin{eqnarray}
  \dot{y}_i &=&-\frac{v_0}{2} \left(\delta \theta_i^2 -\frac{1}{N}
                \sum_j \delta \theta_j^2\right)
                + \dot{\psi} \, x_i
  \label{eq:y0}\\
  \dot{ x}_i &=& v_0 \, \delta \theta_i
                    - \dot{\psi} \, y_i 
                    \label{eq:x0}\\
  \delta \dot{\theta}_i &=&  
   -\gamma \sum_j {\cal L}_{ij} \,\delta \theta_j  - \beta \sum_j
                             {\cal L}_{ij} \,{x}_j +
                             \xi_i +\beta\, {b}_i \,,
\label{eq:pi0}
\end{eqnarray}
where ${b}_i[\delta \theta_i,y_i] = \delta \theta_i \sum_j {\cal L}_{ij}\,
  y_{j}$ is the leading order mixing term generated by the expansion
of Eq. (\ref{eq:cont}). It couples the fast transverse spin wave dynamics of
  $({x}_i,  \delta \theta_i)$ with the slower (driven by $\delta
  \theta_i^2 \ll 1$ terms)
  longitudinal one. Note that in finite systems, angular diffusion of the mean direction of
motion provides further coupling in Eqs.~(\ref{eq:y0})--(\ref{eq:x0}) via
Coriolis-type multiplicative noise terms proportional to $\dot{\psi}$.
In the following we neglect them, since $\psi$ slowly diffuses with a
coefficient $D_\psi\propto N^{-1}$ \cite{BFG}. As we will see, $\tau_\perp\sim\sqrt{N}$, so that for large flocks the
diffusion timescale $D_\psi^{-1}$ is much longer than $\tau_\perp$ and the
mean direction of motion is essentially frozen over a shape oscillation.

To characterize the collective shape modes further, we decompose the Voronoi graph
Laplacian as ${\cal L}(t)=\bar{\cal L}+\delta{\cal L}(t)$, where $\bar{\cal L}$ is an
annealed Laplacian, and neglect the fast graph fluctuations $\delta{\cal L}(t)$ due to
neighbour reshuffling. This approximation is supported by a separation of timescales:
the reshuffling time $\tau_\mu=1/\mu$, with $\mu$ the rate at which each particle's
neighbourhood changes (see End Matter)~\cite{cavagna2014dynamical}, is
measured to be $\tau_\mu\simeq15$ time steps for the parameters of Fig.~\ref{fig:flock}, much shorter
than the characteristic time of the transverse modes,
$\tau_\perp\simeq1750$ time steps.
Averaging over an intermediate timescale then yields the
annealed graph Laplacian $\bar{\cal L}$ with static orthogonal spectral
decomposition  $\sum_j \bar{\cal L}_{ij} w_{j}^{(k)}=\lambda_k
w_{i}^{(k)}$. The infrared spectral behaviour
of locally connected graph Laplacians is universal and insensitive
to local structural disorder \cite{burioni1996universal}.
We can thus approximate
the low-lying spectrum of  $\bar{\cal L}$ by that of a continuum Laplacian with free
boundary conditions and a microscopic scale set by the
characteristic neighbor distance $a$, $\lambda_k= a^2 q_k^2$, where $k>0$
is an integer labeling nonzero modes,
$q_k=\sqrt{\rho_k}/L$ is an effective scalar wavenumber and the
dimensionless geometric factor $\rho_k$ obeys Weyl scaling,
$\rho_k \sim k^{2/d}$ for large
mode index $k$ \cite{Weyl, kroger1, kroger2}.

Before proceeding further, we note that neighbour reshuffling plays an
essential role in the breakdown of linearized hydrodynamics in
Toner-Tu (TT) theory\cite{toner1995long, ginelli2016physics}.
The annealed approximation should therefore be understood as the microscopic analogue of linearized hydrodynamics.

We now focus on the fast transverse sector $(x_i,
\delta \theta_i)$ disregarding Coriolis-type terms in Eqs. (\ref{eq:y0})-(\ref{eq:x0}).
Expanding on the eigenmodes of $\bar{\cal{L}}$, $x_i=\sum_{k}
X_{k}w_{i}^{(k)}$ and $\delta \theta_i=\sum_{k}
\Pi_{k}w_{i}^{(k)}$, 
we get
\begin{eqnarray}
\dot{X}_k &=& v_0 \Pi_k
\label{eq:x1}\\
\dot{\Pi}_k &=&
   -\gamma \lambda_{k} \Pi_{k}  - \beta \lambda_k  X_{k} +
                            \Xi_{k} 
                            + \beta\, B_k\,,
\label{eq:pi1}
\end{eqnarray}
where 
$\Xi_{k}=\sum_i  \xi_i
w_i^{(k)}$. We also denoted the projection
of $ b_i$ on mode
$k$ as $B_k= \sum_h Q_{k h}\Pi_{h}$, where
 $ Q_{k h}[Y]=\sum_p \lambda_p Y_p W_{k p h}$ is the mode coupling
 matrix, $ W_{k p h} = \sum_i w_i^{(k)} w_i^{(p)} w_i^{(h)}$ the
 triple overlap and
 $Y_p$ the projection of the longitudinal coordinate on mode $p$. It
 amounts to a higher order (in the weak-cohesion expansion parameter $\epsilon=a \beta/\gamma \ll 1$) correction to the
 spin-wave dissipation providing the feedback coupling of the
 slow longitudinal sector to the fast
 transverse spin–wave dynamics.
Neglecting it, we are left with an exactly solvable Gaussian
transverse theory, whose low-lying modes describe global shape and
orientational fluctuations of the flock.
We use Eq. (\ref{eq:x1}) to eliminate the spin-wave terms $\Pi_k$ from Eq. (\ref{eq:pi1}) to obtain
\begin{equation}
\ddot{X}_{k} =
   -\gamma_k \dot{X}_{k}  - \beta_k  X_{k} +
                         v_0 \Xi_{k} \,.
\label{eq:x3}
\end{equation}

In this Gaussian and annealed approximation, the lowest transverse modes follow the dynamics of a 
stochastically forced linear oscillator with an effective dissipation
$\gamma_k = \gamma\, \lambda_k$ and an effective harmonic stiffness $\beta_k =
v_0\, \beta\,\lambda_k$. 

Their stationary statistics are 
$\langle X_{k}\rangle=0$ and
\begin{equation}
\langle X_{k}^2\rangle = \frac{v_0^2 \Gamma}{\gamma_k \beta_k} = \frac{v_0 \Gamma}{\gamma \beta}
\frac{1}{a^4q_k^4}\,.
\label{eq:xamp}
\end{equation}
Due to Weyl scaling, the
corresponding mode sum is convergent and the transverse component of
the gyration radius is dominated by the lowest modes,
\begin{equation}
\langle R_\perp^2 \rangle =\frac{1}{N}\sum_i \langle x_i^2
\rangle = \frac{1}{N}\sum_{k>0} \langle X_k^2 \rangle= c_1\, \frac{v_0
  \Gamma}{\gamma \beta} N
\label{RgT}
\end{equation}
where we have assumed the typical neighbour distance $a$ is
independent of flock size, $L^2 \propto N a^2$, and \mbox{$c_1=(L^2/Na^2)^2\sum_{k>0}\rho_k^{-2}$} is an $N$-independent geometric
factor.

The longitudinal sector is driven by the transverse one through the
$\delta\theta_i^2$ term in Eq.~(\ref{eq:y0}). Adiabatic elimination of the fast
transverse spin waves yields an effective Ornstein--Uhlenbeck (OU) dynamics for the
longitudinal modes, $\dot Y_k\simeq - M_kY_k+\Delta_k$, whose positive
relaxation rate $M_k$ and noise amplitude of $\Delta_k$ are dominated by
modes of wavelength comparable to that of mode $k$ (see EM). It follows that
longitudinal and transverse modes share the same static spectrum,
$\langle Y_k^2\rangle \sim \langle X_k^2\rangle \sim
(v_0\Gamma/\gamma\beta)\,\lambda_k^{-2}$.
Summing over modes then gives
$\langle R_\parallel^2\rangle\sim\langle R_\perp^2\rangle \sim \langle
R_g^2\rangle$.

\begin{figure}[t!]	
 \includegraphics[width=0.46\textwidth]{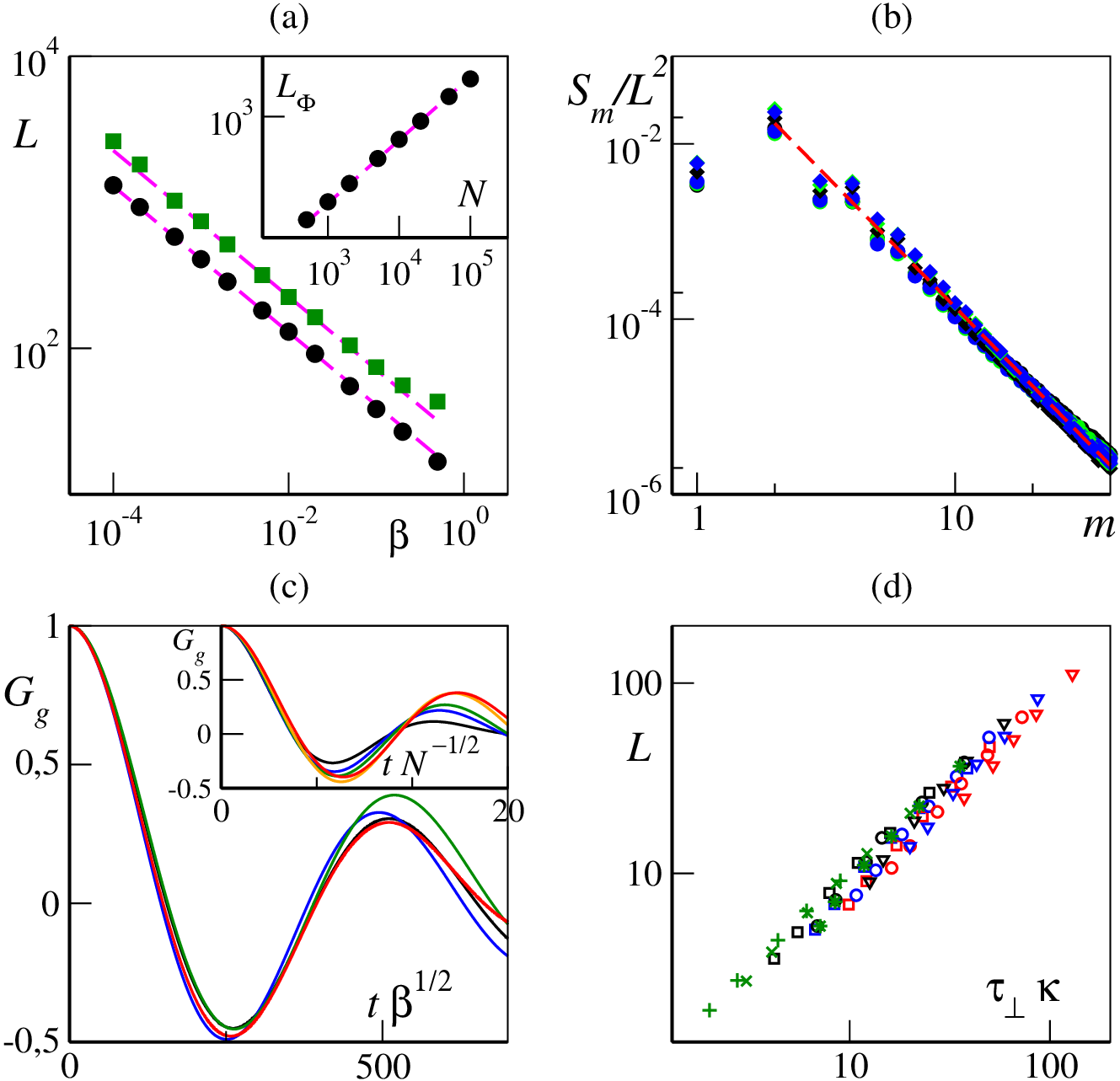}
 \vspace{0.1cm}
 \caption{ (a) $L$ vs.\ $\beta$ for $N=10^4$ and
$\eta=0.3$ (black circles) and $0.5$ (green squares).
The inset shows $L_\Phi=L/\sqrt{1-\Phi}$ vs.\ $N$
at $\beta=0.01$. Dashed lines show the fit to
Eq.~(\ref{Rg2}) with $c_2=0.85$.
(b) $S_m/L^2$ at $\beta=0.01$ for $\beta=0.01$,
          $N=10000$ (black), $N=20000$ (green), $N=50000$ (blue) and
          $\eta=0.3$ (circles) or $\eta=0.6$ (diamonds). 
         The red line indicates $m^{-3}$ scaling.
          (c) Normalized $G_g(t)$ vs. $\beta$ rescaled time for $\eta=0.3$,
          $N=10000$ and $\beta\in [0.01, 0.1]$.
          Inset: Same as in the main panel, but time is rescaled by $N$ with $\beta=0.1$ and $N\in [500, 10000]$.
        (d) $L$ vs. \ $\kappa\tau_\perp$ 
        for different parameters in the underdamped regime. For $v_0=0.5$:
        $\eta=0.3$ ($\Phi \approx 0.96$, squares), $\eta=0.4 $ ($\Phi \approx 0.94$, circles),  $\eta=0.5$
        ($\Phi \approx 0.90$, triangles) and $N=1000$ (black symbols),  $N=2000$ (blue),  $N=5000$
        (red). Furthermore green symbols mark $N=1000$ and $\eta=0.3$ with
        $v_0=0.15$ (+), $v_0=0.3$ (X) and $v_0=0.1$ (*) .}
	\label{Fig2}
      \end{figure}

We can further relate the gyration radius to the polar order
parameter using the spin-wave expansion
\cite{cavagna2018physics} and recalling that, in TT theory, the effective
noise amplitude sets the size of equal-time spin-wave
fluctuations \cite{toner1998flocks}, $1-\Phi \simeq \sum_i \langle
\delta \theta_i^2\rangle/(2N) \sim \Gamma/\gamma$. By
Eq. (\ref{RgT}) we obtain
\begin{equation}
L^2 = \langle R_g^2 \rangle = c_2 \frac{v_0 (1 - \Phi)}{\beta} N \,,
\label{Rg2}
\end{equation}
with $c_2$ a nonuniversal dimensionless constant of order one.
In Fig.~\ref{Fig2}a we have verified the scaling of Eq. (\ref{Rg2}) via numerical simulations of the
discrete-time Vicsek dynamics (\ref{eq:VM}) with an excellent agreement
up to $N=10^5$. 
Since $L^2  \sim a^2 N$, Eq. (\ref{Rg2}) also provides an estimate
of the characteristic length
\begin{equation}
  a \sim \sqrt{v_0 (1 -
    \Phi)/\beta}\,.
  \label{eq:a}
  \end{equation}
The weak-cohesion condition then reads $a \beta \sim \sqrt{v_0 \beta (1 -
  \Phi)} \ll \gamma$.

We have seen that bulk longitudinal and transverse modes share the same spectrum
$\sim q_k^{-4}$. The boundary structure factor is then obtained by integrating the
bulk spectrum over the wavevector component normal to the boundary
contour~\cite{ElAlaouiFaris2009}, accounting for the observed
$S_m\sim m^{-3}$ algebraic decay in the range where the contour can be treated as
locally flat and smooth, $1<m\ll 2\pi L/a$.
The mode sums yielding $S_m$ and $L^2$
are linear in the same variances, $\langle X_k^2\rangle\sim\langle
Y_k^2\rangle\propto\lambda_k^{-2}$, so that the amplitude
of $S_m$ is set by the squared flock size up to a shape-dependent constant of order
one. For geometrically similar flocks, we expect $S_m\sim L^2m^{-3}$,
as confirmed by the numerical collapse shown in Fig.~\ref{Fig2}b.

We finally discuss dynamical properties. Eq. (\ref{eq:x3}) yields the
dispersion relation $\omega_k^{\pm} = \pm \Omega_k - i (\gamma/2) a^2
q_k^2$ with
\begin{equation}
      \Omega_k=\sqrt{v_0 \beta a^2 q_k^2-\frac{\gamma^2a^4q_k^4}{4}}
      \sim q_k\,.
      \label{eq:omega}
    \end{equation}
Since the oscillation frequency vanishes linearly with
$q_k$, while the damping rate vanishes quadratically,
the longest-wavelength modes become progressively less
damped as the flock grows.
Specifically, mode $k$ is underdamped whenever
$L/a > [\gamma^2 \rho_k/(4 v_0\beta)]^{1/2}$.
Thus, even in the alignment-dominated regime, sufficiently
large flocks display underdamped collective modes despite
the purely overdamped nature of the microscopic Vicsek
dynamics. The corresponding transverse mode autocorrelations
follow directly from Eq.~(\ref{eq:x3}),
$\langle X_k(t)X_h(0)\rangle =
\delta_{kh}\langle X_k^2\rangle C_k(t)$, where
\begin{equation}
C_k(t)=e^{-\frac{\gamma_k}{2}|t|}
\left[\cos(\Omega_k t)+\frac{\gamma_k}{2\Omega_k}
\sin(\Omega_k |t|)\right]\,.
\label{eq:xt}
\end{equation}

For large flocks, the lowest transverse mode defines a
characteristic time $\Omega_1^{-1} \approx L/(a\sqrt{\rho_1 v_0\beta})
\sim \sqrt{N}/(\sqrt{v_0\beta})$. We verified numerically that this timescale
largely controls the global shape oscillations encoded by the
autocorrelation function $G_g(t)$.
Fig.~\ref{Fig2}c reveals a
satisfactory collapse
 when time is properly rescaled by either $\beta^{1/2}$
 or $N^{-1/2}$, suggesting $\tau_\perp \sim \Omega_1^{-1}$
\footnote{Note, however, that our Gaussian theory cannot
account for the negative lobe exhibited by $G_g(t)$.
Indeed, since $R_g^2$ is a sum of squared mode amplitudes,
Wick's theorem expresses $G_g(t)$ for centered Gaussian
modes as a sum of squared two-time correlations, which is
necessarily nonnegative.
While the characteristic timescale of $G_g(t)$ is well
described by the linear Gaussian theory, accounting for
network fluctuations $\delta{\cal L}(t)$ is essential
to capture its full shape~\cite{inprep}.}.
Combining this relation with Eq. (\ref{Rg2}) eliminates
both $\beta$ and $N$, and leads to the particularly simple relation
\begin{equation}
L = \kappa\,\tau_\perp, \qquad \kappa(v_0,\Phi) = c_3\, v_0\sqrt{1-\Phi},
\label{Ltau}
\end{equation}
with $c_3$ another order-one constant.
The velocity $\kappa$ has a transparent meaning. Since
$\Omega_k \simeq a q_k\sqrt{v_0\beta}$, shape deformations propagate as
transverse waves with speed $c_0 = a\sqrt{v_0\beta}$, and Eq.~(\ref{eq:a})
gives $c_0\sim v_0\sqrt{1-\Phi}$, the typical transverse speed of
individuals. Shape oscillations are thus set by the time a
transverse wave takes to cross the flock.
Accordingly, the typical flock size of systems with different
$\beta$, $v_0$ and $\eta$ collapses onto a single line of unit slope
when plotted against $\kappa\tau_\perp$, as verified in Fig.~\ref{Fig2}d.

To summarize, combining numerical simulations of a minimal
Vicsek-like model with an annealed graph theory, we have shown
that attractive torques growing linearly with the separation
between local neighbours can sustain stable finite flocks moving
in open space.
Despite their lack of internal structure,
these flocks exhibit a well-defined boundary whose
fluctuation spectrum, $S_m\sim m^{-3}$, displays a stronger
infrared divergence than that of two-dimensional equilibrium
droplets, for which capillary wave theory predicts
$S_m\sim m^{-2}$~\cite{tuzel2010}. The nonequilibrium scaling follows
directly from the $q^{-4}$ bulk spectrum of collective
displacements predicted by our annealed theory.
Remarkably, the same boundary spectral exponent has recently been
observed in milling fish schools and accounted for by
linearized Toner--Tu hydrodynamics supplemented by a
dynamical boundary condition~\cite{BartoloPC}.

The same collective modes that govern boundary
fluctuations give rise to underdamped global shape
oscillations in sufficiently large flocks, despite the
first-order relaxational nature of the microscopic dynamics.
Our theory relates their characteristic timescale to the
time required for a transverse wave to cross the flock,
yielding a directly testable relation involving only
experimentally measurable quantities.
Importantly, the underdamped dynamics discussed here
emerges from the coupling between transverse displacements
and heading fluctuations, without requiring the behavioural
inertia introduced in Ref.~\cite{attanasi2014information}
to explain information propagation during collective turns
in starling flocks. Underdamped normal modes have also
recently been predicted in dense self-aligning active
solids, but only upon approaching a dynamical transition to sustained
oscillations~\cite{Kammeraat2026}.

Our analytical results rely on an annealed approximation,
the microscopic analogue of linearized Toner--Tu
hydrodynamics. By analogy with homogeneous polar flocks,
one may conjecture that nonlinear corrections could be
incorporated, at least naively, by renormalizing the
long-wavelength scaling of the damping rate,
$\gamma_k\sim (a q_k)^z$, with $z=4/3$ in two
dimensions~\cite{mahault2019quantitative,chate_solon}.
Such a renormalization would give $\langle R_g^2\rangle\sim N^{2/3}$ and
$S_m\sim m^{-7/3}$ instead. We see no sign of these nonlinear
corrections up to $N \approx 10^5$.

Our approach can be extended to three spatial dimensions and to attractive torques that grow nonlinearly
with neighbor separation \cite{inprep}.

We finally stress that our predictions involve only measurable quantities that can be extracted from field recordings of animal groups.
They thus offer a direct way to test whether the shape of finite
animal groups showing collective motion is governed by the
collective modes of (linearized) TT theory.\\

\begin{acknowledgments}
We thank D. Bartolo for insightful suggestions, in particular for drawing
our attention to boundary fluctuations, N. Kyriakopoulos for his involvement
in an earlier stage of this work, and H. Chat\'e and J. Toner for
stimulating discussions. F.G. acknowledges support from MUR through
PRIN 2020 Grant No.~2020PFCXPE.
\end{acknowledgments}

\section*{Declaration of AI use}
The authors used OpenAI’s ChatGPT (version 6.3 Astra) and Anthropic’s
Claude (Opus 5.5) to identify relevant literature and for writing code
used in the post-processing of simulation data.
The authors fully verified all literature and code used, and
take full responsibility for the final text and its scientific content.

\bibliography{bibliography}    

\pagebreak
\appendix
\section{END MATTER}

\subsection{Observables and numerical protocols}
{\it Boundary structure factor.} Deformations of the boundary with respect to a
circular shape are characterized by the Fourier coefficients
\begin{equation}
\tilde r_m=\frac{1}{2\pi}\oint_{\partial {\cal F}}\! d\theta\;
r(\theta)\,e^{-im\theta}\,,
\label{eq:rm}
\end{equation}
where $r$ and $\theta$ are the polar coordinates of the instantaneous $\alpha$-shape
boundary $\partial\cal F$ in the centre-of-mass frame, with $\theta$ measured from the
mean direction of motion. The integral follows the whole contour:
where the boundary has overhangs, $r$ is not a single-valued function
of $\theta$, and the portions winding back contribute with
$d\theta<0$.
Numerically, the integral is evaluated edge by edge with angular
resolution $\delta\theta=4\cdot 10^{-3}$. 

{\it Pair correlation function.} It measures the typical probability of finding a particle
at distance $r$ from a reference particle,
\begin{equation}
g(r)=\frac{1}{2\pi r\,\Delta r\,\langle \rho\, n_c(r)\rangle}\left\langle \sum_{i=1}^{n_c(r)}\sum_{j\neq i}\delta_{\Delta r}(r-r_{ij})\right\rangle\,,
\end{equation}
where $\delta_{\Delta r}$ is a Dirac delta
discretized and adimensionalized over a binning $\Delta r=0.5$ and $\rho$ the instantaneous
group number density estimated via the $\alpha$-shape area. To avoid boundary
distortions, for any given $r$ we only consider the $n_c(r)$ particles
farther than $r+\Delta r$ from the boundary $\partial {\cal F}$.

{\it Other observables.} The neighbour exchange rate is defined as
\begin{equation}
\mu=\left\langle\frac{1}{N}\sum_{i=1}^{N}\frac{1}{m_i}\sum_{j=1}^{N}
\left|\mathcal N_{ij}(t+1)-\mathcal N_{ij}(t)\right|\right\rangle ,
\end{equation}
while the longitudinal and transverse squared gyration radii are
defined as $R_\parallel^2 = N^{-1} \sum_i y_i^2$ and \mbox{$R_\perp^2 = N^{-1} \sum_i x_i^2$}.

{\it Numerical protocols.} Numerical runs typically start from particles placed at
random in a compact region with parallel headings. After a proper transient needed by
the system to relax to its stationary state, averages of $R_g^2$, $P$ and $\mu$ are
typically evaluated over $3\cdot10^5$ to $3\cdot10^6$ time steps. Numerical estimates of
$S_m$ and $g(r)$ require computing the $\alpha$-shape boundary of instantaneous
stationary snapshots, which we did every $\simeq\tau_\perp/2$ time steps with
$\alpha=3a$. Averages in Fig.~\ref{fig:flock}b,d have been taken over 54 such snapshots,
while in Fig.~\ref{Fig2}b we used about 900 snapshots. Error bars (one
standard error) in Fig.~\ref{Fig2} are typically comparable to or
smaller than symbol size and therefore are not reported.
 
\subsection{Mode coupling corrections}
The leading mode-coupling corrections to the Gaussian solution of the
transverse sector due to $B_k$ can be computed through the Lyapunov
equation. In the following, we only consider modes with $k>0$:
  the zero mode only describes uniform translations of the positions
  and global rotations of the headings, which are removed by working in the co-rotating centre-of-mass frame.
Defining the stacked vector ${\bf
  Z}_k=(X_k ,\Pi_k)$ we rewrite
Eqs. (\ref{eq:x1})-(\ref{eq:pi1}) as
\begin{equation}
\dot{\bf Z}_k = \sum_h A_{kh}{\bf Z}_h + K\,
\Xi_{k}
\label{eq:Z}
\end{equation}
where $K=(0,1)^T$ and $A_{kh}=A^{(0)}_{k}\delta_{kh} + \delta
A_{kh}$,
with
\begin{equation}
  A^{(0)}_{k}= \left(\begin{array}{c c}
                        0 & v_0 \\
                        -\beta \lambda_k & -\gamma\lambda_k
                      \end{array} \right)\,\,\,\,\,\,\mbox{and}\,\,\,\,\,
                    \delta A_{kh}= \left(\begin{array}{c c}
                        0 & 0 \\
                        0 & \beta Q_{kh}
                      \end{array} \right)\,,
                  \end{equation}
where $Q_{kh}[Y] \sim a\lambda_k$ is the mode coupling matrix introduced in the main
text. Compared with the spin-wave damping $\gamma\lambda_k$ in $A^{(0)}_k$, $\delta A_{kh}$ is
thus $O(a\beta/\gamma)$, which shows the perturbative nature of the mode-coupling
correction to the transverse sector in the weak-cohesion regime.

In the weak-cohesion regime the linear operator $A$ is Hurwitz-stable (negative
real part eigenvalues) and Eq.(\ref{eq:Z}) admits a stationary
solution. Its covariance matrix $\boldsymbol{\Sigma}_{kh}=\langle {\bf Z}_k {\bf Z}_h^T\rangle$ can be
computed through the Lyapunov equation 
\begin{equation}
  \sum_p\left[A_{kp} \boldsymbol{\Sigma}_{ph} +
    \boldsymbol{\Sigma}_{kp} A_{hp}^T \right] =
 -2  \Gamma \delta_{kh}\, K K^T\,,
  \end{equation}
which in turn can be solved perturbatively. Defining $\boldsymbol{\Sigma} =
\boldsymbol{\Sigma}^{(0)} + \delta \boldsymbol{\Sigma}$ and treating the slow longitudinal
variables adiabatically, we obtain on the fast transverse timescale
the Gaussian equation 
\begin{equation}
A^{(0)}_{k} \boldsymbol{\Sigma}^{(0)}_{kh} +
\boldsymbol{\Sigma}^{(0)}_{kh} (A^{(0)}_{h})^T = - 2\Gamma
\delta_{kh}\, K K^T\,.
\end{equation}
The Gaussian covariance matrix is diagonal in mode space, $\boldsymbol{\Sigma}^{(0)}_{kh} \propto
\delta_{kh}$, with diagonal variances given by Eq. (\ref{eq:xamp}) and
\begin{equation}
\langle \Pi_{k}^2\rangle_{\rm 0} = \frac{\Gamma}{\gamma \lambda_k}\,,
\label{eq:piamp}
\end{equation}
where $\langle \cdot \rangle_{\rm 0}$ denotes Gaussian
expectations. Spin-wave autocorrelations obey
\begin{equation}
  v_0^2 \langle \Pi_{k}(t)
\Pi_{k}(0)\rangle_{\rm 0}=- \partial_t^2 \langle X_{k}(t)X_{k}(0)\rangle_{\rm 0}\,.
\end{equation}
Inserting Eq. (\ref{eq:xt}) and using
Eqs. (\ref{eq:piamp}), (\ref{eq:omega}) one has
\begin{equation}
\langle\Pi_{k}(t)\Pi_{k}(0)\rangle_{\rm 0} = \frac{\Gamma}{\gamma \lambda_k}
e^{-\frac{\gamma_k}{2} |t|}\left[\cos(\Omega_k t) - \frac{\gamma_k}{2
    \Omega_k}\sin(\Omega_k |t|)\right]\,.
    \label{eq:pit}
\end{equation}

Mode coupling corrections $\delta \boldsymbol{\Sigma}$ are then computed from the
first-order Lyapunov equation 
\begin{equation}
\delta A_{kh} \boldsymbol{\Sigma}^{(0)}_{hh} + \boldsymbol{\Sigma}^{(0)}_{kk} (\delta A_{hk})^T
+ A^{(0)}_{k} \delta \boldsymbol{\Sigma}_{kh} + \delta \boldsymbol{\Sigma}_{kh} (A^{(0)}_{h})^T =0\,.
\end{equation}
We are particularly interested in corrections to the
transverse velocity covariance, which determines the
longitudinal dynamics. Straightforward algebra gives
\begin{equation}
\Sigma_{kh}^{\pi\pi}\equiv \langle \Pi_{k} \Pi_{h}\rangle_Y =
\Gamma \left(
\frac{\delta_{kh}}{ \gamma \lambda_k} + \frac{\beta}{\gamma}
\frac{(\lambda_k+\lambda_h) Q_{kh}[Y]}{\Lambda_{kh}}\right)
\label{eq:pipi}
\end{equation}
where
\begin{equation}
  \Lambda_{kh} = \gamma \lambda_k\lambda_h
  (\lambda_k+\lambda_h)+\frac{\beta v_0}{2 \gamma}
  (\lambda_k-\lambda_h)^2
\end{equation}
and the conditional mean $\langle \cdot
  \rangle_Y$ indicates the adiabatic expectation value at fixed
  longitudinal variables.

Note that Eq. (\ref{eq:piamp}) displays the familiar infrared enhancement
of spin-wave fluctuations of the linearized theory, with their
summed variance growing logarithmically with system size. Nonlinear TT
corrections, not captured by our Gaussian linear theory, are
implicitly assumed to
regularize them, an assumption used to derive Eq.~(\ref{Rg2}).

\subsection{Longitudinal dynamics}
We discuss the slow longitudinal dynamics (\ref {eq:y0}) neglecting the 
Coriolis-like term. In mode space the center-of-mass subtraction
vanishes and we are left with
\begin{equation}
\dot{Y}_k=-\frac{v_0}{2} \sum_{hp}W_{khp}  
  \Pi_{h} \Pi_{p} \,.
\end{equation}
Separating the adiabatic expectation from fluctuations we write
$
\dot{Y}_k = - \frac{v_0}{2} \sum_{hp}W_{khp} \langle 
  \Pi_{h}\Pi_{p}\rangle_Y + \Delta_k $, where
\begin{equation}
\Delta_k (t) \equiv -\frac{v_0}{2}\sum_{hp}W_{khp}
\left[
\Pi_{h}(t) \Pi_{p}(t)
-\langle \Pi_{h} \Pi_{p}\rangle_Y
\right]
\end{equation}
is a zero-mean effective noise, decorrelated on the
slow longitudinal timescales, $\langle
\Delta_k(t) \Delta_{h}(t') \rangle \approx 2D_{kh}
\delta(t-t')$. We can compute its Gaussian level amplitude
via Wick's theorem and inserting Eq. (\ref{eq:pit}),
\begin{equation}
  D_{k h}  \approx \int_0^\infty \!dt  \langle\Delta_k(t) \Delta_{h}(0)
\rangle_{\rm 0} = 
\frac{v_0^2 \Gamma^2}{2\gamma^2} 
\sum_{p\ell}\frac{W_{kp\ell}W_{hp \ell}}{ \Lambda_{p\ell}}
\end{equation}

Inserting the covariance (\ref{eq:pipi}) in the deterministic part, we
finally obtain the
linear equation
\begin{equation}
  \dot{Y}_k = F_k - \sum_{h}M_{kh}Y_h +  \Delta_k
\label{eq:YOU}
\end{equation}
with 
the drift term
\begin{equation}
F_k = -\frac{v_0\Gamma}{2\gamma} \sum_{p}
\frac{W_{kpp}}{\lambda_p}=-\frac{v_0}{2}\sum_i w_i^{(k)}\langle \delta \theta_i^2\rangle_0
\label{eq:Fk}
\end{equation}
and the relaxation matrix
\begin{equation}
  M_{kh} =
\frac{v_0\Gamma}{2\gamma}\beta
\lambda_h
\sum_{p \ell}
W_{kp\ell}W_{hp\ell}\,
\frac{\lambda_p+\lambda_\ell}{\Lambda_{p\ell}} \,
\label{eq:Mkk}
\end{equation}
which has real positive eigenvalues, being the product $M=U\,\mathrm{diag}(\lambda)$ of a
positive diagonal matrix and a symmetric matrix $U$, positive definite by the
completeness of the Laplacian eigenvectors. This ensures longitudinal stability.

To proceed further, we note that in a translation-invariant graph, the
eigenvectors $w_i^{(k)}$ are plane waves and obey the triple overlap selection rule
\mbox{$W_{khp}=N^{-1/2}\delta_{0,k+h+p}$}. This implies that the diffusion and
relaxation matrices are approximately diagonal, $D_{kh} \approx \delta_{kh}
D_k$ and $M_{kh} \approx \delta_{kh}M_k$, with
\begin{equation}
D_k\!=\!\frac{1}{N}\frac{v_0^2\Gamma^2}{2\gamma^2}\sum_p
\frac{1}{\Lambda_{p,k-p}}\,;\quad M_k\!=\!\frac{\beta
  \lambda_k}{N}\frac{v_0\Gamma}{2\gamma}\sum_p
\frac{\lambda_p +\lambda_{k-p}}{\Lambda_{p,k-p}}\,,
\end{equation}
where we used the
  plane wave degeneracy $\lambda_{-p}=\lambda_p$.
Moreover, orthogonality to the uniform zero
mode implies $\sum_iw_i^{(k)}=0$ for $k>0$. Therefore the
drift (\ref{eq:Fk}) vanishes for fully homogeneous spin wave
fluctuations and in our system we have $F_k \approx 0$. 
Both results hold up to subdominant corrections due to local disorder
\cite{GarciaTrillos2019, Rousselle2015} and boundary
effects. Note that a small nonvanishing drift induces a small but
finite $\langle Y_k\rangle$ which in turn manifests itself as fore-aft
asymmetry, producing the sharp front and a more diffuse rear
observed in Fig.~\ref{fig:flock}a and in the SM movie.

In this approximation Eq.~(\ref{eq:YOU}) reduces to the scalar OU process 
quoted in the main text, whose stationary variance is
\begin{equation}
\langle Y_k^2\rangle\simeq\frac{D_{k}}{M_{k}}=\frac{v_0\Gamma}{\gamma\beta}\,
\frac{1}{\lambda_k}\,
\frac{\sum_{p}\Lambda_{p,k-p}^{-1}}{\sum_{p}(\lambda_p +\lambda_{k-p})\Lambda_{p,k-p}^{-1}} .
\label{eq:Yvar}
\end{equation}
Although $M$ originates from an $O(a\beta/\gamma)$ correction to the transverse
covariance, it is the only $Y$-dependent contribution to the
longitudinal dynamics; its smallness ensures the separation between slow longitudinal and fast transverse timescales assumed
above. Both sums in Eq.~(\ref{eq:Yvar}) are dominated by modes of
wavelength comparable to that of mode $k$, so that their ratio scales as
$\lambda_k^{-1}$ and
$\langle Y_k^2\rangle\sim(v_0\Gamma/\gamma\beta)\,\lambda_k^{-2}$, with the same infrared
scaling as $\langle X_k^2\rangle$, see Eq.~(\ref{eq:xamp}).

Beyond the diagonal approximation, the scaling similarity $\langle
Y_k^2\rangle\sim \langle X_k^2\rangle$ can also be obtained from the
full solution of the multivariate OU process (\ref{eq:YOU}) under the
weaker hypothesis of statistical homogeneity of the annealed graph beyond the local scale~\cite{inprep}.

\end{document}